\documentclass[pdflatex,sn-mathphys-num]{sn-jnl}
\usepackage{graphicx}%
\usepackage{multirow}%
\usepackage{amsmath,amssymb,amsfonts}%
\usepackage{amsthm}%
\usepackage{mathrsfs}%
\usepackage[title]{appendix}%
\usepackage{xcolor}%
\usepackage{textcomp}%
\usepackage{manyfoot}%
\usepackage{booktabs}%
\usepackage{algorithm}%
\usepackage{algorithmicx}%
\usepackage{algpseudocode}%
\usepackage{listings}%
\theoremstyle{thmstyleone}%
\theoremstyle{thmstyletwo}%
\theoremstyle{thmstylethree}%
\usepackage{hyperref}
\hypersetup{
    hidelinks,
    pdfencoding=auto
}

\begin{document}

\title{Approaching efficiency bounds at maximum power in Carnot cycles}

\author[1]{\fnm{Pattarapon} \sur{Tanalikhit}}

\affil[1]{\orgdiv{Department of Physics}, \orgname{Korea Advanced Institute of Science and Technology}, \orgaddress{\street{Daehak-ro Rd}, \city{Daejeon}, \postcode{34141}, \country{Republic of Korea}}}

\author*[2]{\fnm{Wittaya} \sur{Kanchanapusakit}}\email{wittaya.kan@kmutt.ac.th}

\affil[2]{\orgdiv{Department of Physics}, \orgname{King Mongkut's University of Technology Thonburi}, \orgaddress{\street{Pracha Uthit Rd}, \city{Bangkok}, \postcode{10140}, \country{Thailand}}}

\abstract{Accounting for the finite cycle time set by the piston speed, we analyze low-dissipation Carnot cycles with classical, quantum, and photon gases, determining the efficiency at maximum power, which is bounded by universal limits. These bounds can be closely approached at physically realizable source–sink temperature ratios, and the rate of approach can be tuned by the working substance and the difference in dissipation between the hot and cold branches. In the slow-piston limit, the maximum power is set by the temperature ratio and the isothermal expansion ratio, while the efficiency approaches the Carnot value.}




\maketitle

\section{Introduction}
The Carnot cycle is an idealized thermodynamic cycle that describes the most efficient possible heat engine operating between a hot reservoir of temperature $T_H$ and a cold reservoir of temperature $T_C$. The corresponding Carnot efficiency
\begin{equation}
\eta_C = 1 - \frac{T_C}{T_H}
\label{eq:Carnot_eff}
\end{equation}
sets the upper bound on the efficiency of energy transfer from a hotter body to a cooler one \cite{Landau_Lifshitz_1980_StatPhys1}. In practice, however, the power output of the Carnot engine is negligible, since the cycle must proceed infinitely slowly to maintain equilibrium at all stages. To address this limitation, Curzon and Ahlborn introduced finite thermal conductances at the hot and cold isotherms while keeping the adiabatic stages spontaneous, leading to an efficiency at maximum power lower than $\eta_C$ \cite{Curzon_Ahlborn_1975}. The introduction of finite-time heat cycles stimulated extensive studies of efficiency at maximum power for a wide range of heat-engine models and heat-transfer laws \cite{Vos_1985,Chen_Yan_1989,Van_den_Broeck_2005,Schmiedl_2008, Rebhan_1987}, including the role of dissipation \cite{Esposito_2010,Yan_2012,Singh_2018,Abiuso_2020} and extensions to other heat engines \cite{Guo_2013} as well as quantum information engines \cite{Fadler_Friedenberger_Lutz_2023}. While universal efficiency–power trade-off relations forbid attaining Carnot efficiency at finite power \cite{Allahverdyan_etal_2013,Shiraishi_Saito_Tasaki_2016}, the extent to which this limit can be approached under realistic dynamics remains an active topic of investigation \cite{Holubec_Ryabov_2017,Johnson_2018}. 

\begin{figure}[t]
\centering
\includegraphics[width=1.0\linewidth]{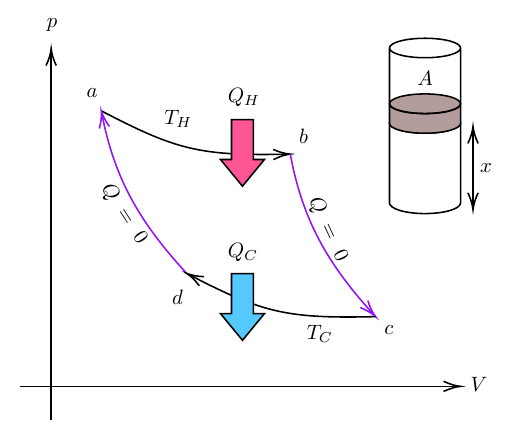}
    \caption{Pressure–volume diagram of the Carnot cycle for a gas in a cylinder with a movable piston of area $A$, with volume changes governed by the piston displacement $x$.}
    \label{fig:pv_diagram_carnot}
\end{figure}

A finite-time Carnot cycle can also be constructed by allowing finite piston speeds \cite{Agrawal_Menon_2009_Power,Agrawal_2009_CurzonAhlborn,Abe_2011}. A piston-speed formulation fixes the cycle time kinematically: the piston moves at a prescribed finite speed, making the cycle period an explicit function of the stroke length and speed, which serves as a parameter for power optimization \cite{Izumida_2009,Izumida_2008}. A refined local-equilibrium kinetic Carnot cycle built from the nonequilibrium distribution near a moving piston further quantifies the efficiency at maximum power beyond the simplest equilibrium-closure assumptions \cite{Izumida_2017}. At the microscopic scale, a single-particle Carnot cycle with a finite-speed piston exhibits power output \cite{Hoppenau_2013} and efficiency \cite{Proesmans_2015} that depend on the piston speed. Recent experiments implementing finite-time Carnot cycles with a sealed-gas working substance observe efficiencies close to half the Carnot efficiency at maximum power \cite{Zhai_2023}.

Despite several finite-time Carnot models establishing universal bounds on the efficiency at maximum power, it remains unclear whether these bounds are physically attainable. Moreover, although the bounds are universal, how the working substance influences the rate of approach to these bounds remains largely unexplored. Here, we address this question by studying Carnot cycles with classical, Fermi, Bose, and photon gases using a finite–piston-speed formulation.

\section{Efficiency at Maximum Power}

\subsection{Weak-dissipation heat transfer}

Consider a Carnot cycle in Fig. \ref{fig:pv_diagram_carnot}, consisting of two isothermal branches ($a\to b$ at $T_H$ and $c\to d$ at $T_C$) and two adiabatic branches ($b\to c$ and $d\to a$). Along $a \to b$, the system absorbs heat $Q_H$ with reversible entropy change $\Delta S_H$, while along $c \to d$ it releases $Q_C$ ($Q_C<0$) with entropy change $\Delta S_C$. Each $\Delta S_i$ ($i=H,C$) consists of a contribution from heat transfer, $Q_i/T_i$, along the corresponding isothermal branch and an additional contribution from dissipation. In the small-dissipation limit, the generated irreversible entropy scales inversely with the reservoir contact time. Let $\tau_H$ and $\tau_C$ denote the contact times with the hot and cold reservoirs, respectively. The entropy changes along the isothermal branches are given by \cite{Esposito_2010,Singh_2018}
\begin{align}
    \Delta S_H &= \frac{Q_H}{T_H}+\frac{\Sigma_H}{\tau_H}, 
    \label{eq:Delta S_H}\\
    \Delta S_C &= \frac{Q_C}{T_C}+\frac{\Sigma_C}{\tau_C},
    \label{eq:Delta S_C}
\end{align}
where $\Sigma_H$ and $\Sigma_C$ are dissipation coefficients. Dissipation is assumed to be dominated by the isothermal branches. After a complete cycle, the system returns to its initial state, so the total entropy change vanishes: $\Delta S_H+\Delta S_C =0$. 

The expressions for the entropy of ideal classical and quantum gases are summarized as follows\footnote{For a classical ideal gas, the entropy follows the Sackur–Tetrode equation \cite{Nagata_2018}. For ideal quantum gases, we focus on the low-temperature regime: temperatures $T\ll T_F$, where $T_F$ is the Fermi temperature for a Fermi gas and $T$ is below the Bose–Einstein condensation temperature for a Bose gas \cite{Kozharin_Levashov_2021, Poluektov_2017}. The photon gas is treated separately due to its massless nature and vanishing chemical potential \cite{Lee_2001_PhotonGas}.}:
\begin{equation}
S(T,V) \propto
\begin{cases}
\ln\left(T^{3/2}V\right)+\textrm{const.}, &\textrm{classical}, \\
TV^{2/3}, &\textrm{Fermi}, \\
T^{3/2} V, &\textrm{Bose}, \\
T^{3}V, &\textrm{photon}.
\end{cases}
\label{eq:entropy}
\end{equation}
Imposing the condition $dS=0$ yields adiabatic relations in the form 
\begin{equation}
    VT^n = \textrm{const.},
\label{eq:adiabatic}
\end{equation}
where $n=3/2$ for the ideal gas of massive particles and $n=3$ for massless particles. 

\subsection{Finite piston speed}

In this article, the finite cycle time is modeled through the piston speed. In Fig.~1, the gas volume is given by $V=Ax$, where $A$ denotes the cross-sectional area of the cylinder and $x$ the length of the gas column. During one cycle, the piston travels a total distance
$\Delta x = (x_b - x_a) + (x_c - x_b) + (x_c - x_d) + (x_d - x_a) = 2(x_c - x_a) = 2(V_c - V_a)/A$, where the geometry of the Carnot cycle has been used. Let $\bar{v}$ denote the average piston speed, giving the cycle time $\tau =\Delta x/\bar{v}=2(V_c-V_a)/\bar{v}A$. Applying Eq. (\ref{eq:adiabatic}) to the branch $b \rightarrow c$, one can write $V_c /V_b= (T_H/T_C)^n$, giving
\begin{equation}
    \tau = \frac{2}{\bar{v}A}\left[\left(\frac{T_H}{T_C}\right)^n V_b-V_a \right].
\label{eq:cycle_time}
\end{equation}
The cycle time increases with both the temperature difference and the isothermal volume change. While Ref.~\cite{Esposito_2010} decomposes the cycle time as $\tau_H+\tau_C$, the present approach fixes $\tau$ kinematically through the piston motion.

In our model, the contact times scale inversely with the piston speed, $\tau_{H,C} \propto 1/\bar{v}$. A displacement $\Delta x$ completed over a time $\tau_{H,C}$ corresponds to a boundary velocity $\bar{v} \sim \Delta x/\tau_{H,C}$, and thus to a driving rate $\dot V \sim A\Delta x/\tau_{H,C}$. Near equilibrium, the irreversible entropy production rate, $\dot S_{\mathrm{irr}}$, is quadratic in the thermodynamic driving force \cite{Izumida_2009}, yielding $\dot S_{\mathrm{irr}} \propto \dot V^{2} \sim 1/\tau_{H,C}^2$. Integration over the stroke duration then gives $\Delta S_{\mathrm{irr}}=\int_0^{\tau_{H,C}} \dot S_{\mathrm{irr}},dt \propto 1/\tau_{H,C}$, consistent with the low-dissipation form assumed in Eqs. (\ref{eq:Delta S_H}) and (\ref{eq:Delta S_C}). This shows that the low-dissipation entropy production scaling is compatible with the kinematic piston constraint. The dissipation coefficients $\Sigma_H$ and $\Sigma_C$ characterize intrinsic transport properties at the system–reservoir interfaces and therefore do not depend on the piston speed.

We now discuss the work $W$ resulting from heat transfers, defined as $W=Q_H+Q_C$. Using Eqs. (\ref{eq:Delta S_H}) and (\ref{eq:Delta S_C}), together with $\Delta S_H+\Delta S_C =0$, we obtain
\begin{equation}
W=(T_H-T_C)\Delta S_H - \frac{T_H\Sigma_H}{\tau_H} - \frac{T_C\Sigma_C}{\tau_C}.
\end{equation}
The durations of the hot and cold isothermal contacts are $\tau_H=(V_b-V_a)/(\bar{v}A)$ and $\tau_C=(V_c-V_d)/(\bar{v}A)=(T_H/T_C)^n (V_b-V_a)/(\bar{v}A)$, respectively. With $\tau$ given by Eq.~(\ref{eq:cycle_time}), the resulting power, $P=W/\tau$, is
\begin{align}
    P &= \frac{(T_H-T_C)\Delta S_H - \dfrac{T_H\Sigma_H}{\dfrac{V_b-V_a}{\bar{v}A}} - \dfrac{T_C\Sigma_C}{\left(\dfrac{T_H}{T_C}\right)^n \dfrac{(V_b-V_a)}{\bar{v}A}}}{\dfrac{2}{\bar{v}A}\left[\left(\dfrac{T_H}{T_C}\right)^n V_b-V_a \right]} \nonumber \\
    &=\frac{\dfrac{\bar{v}A}{2}(T_H-T_C)\Delta S_H-\dfrac{\bar{v}^2 A^2}{2(V_b-V_a)}\left[T_H\Sigma_H+T_C\Sigma_C\left(\dfrac{T_C}{T_H}\right)^n\right]}{\left(\dfrac{T_H}{T_C}\right)^n V_b-V_a }.
\label{eq:P}
\end{align}
The power is expressed as a power-series expansion in the piston speed $\bar{v}$.

\begin{figure}[t]
\centering
\includegraphics[width=0.8\linewidth]{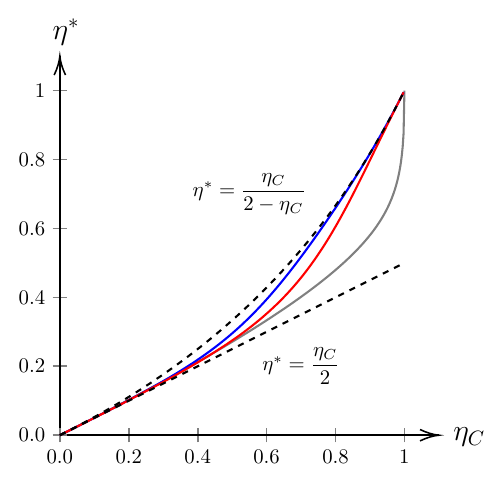}
\caption{Efficiency at maximum power as a function of the Carnot efficiency $\eta_C$. The upper and lower bounds are indicated by dashed lines. The cases $n=3/2$ (red) and $n=3$ (blue) with $\Sigma_C/\Sigma_H= 10$ are shown, and are compared with the result of Ref. \cite{Esposito_2010} (grey) at the same $\Sigma_C/\Sigma_H$. }
\label{fig:eta_star}
\end{figure}

Allowing $\bar{v}$ to vary, we find that $P$ in Eq. (\ref{eq:P}) is maximized at $\bar{v} = \bar{v}_m$, where 
\begin{equation}
  \bar{v}_m = \frac{V_b-V_a}{2A}\frac{(T_H-T_C)\Delta S_H}{T_H\Sigma_H+T_C\Sigma_C\left(\dfrac{T_C}{T_H}\right)^n}.
\label{eq:v_m}
\end{equation}
Evaluating the efficiency, $\eta=1+Q_C/Q_H$, at this speed yields the efficiency at maximum power
\begin{equation}
    \eta^{*} 
    = \frac{\eta_C \left[1+\left(\dfrac{T_C}{T_H}\right)^{n+1}\dfrac{\Sigma_C}{\Sigma_H}\right]}{1+\dfrac{T_C}{T_H}+2\left(\dfrac{T_C}{T_H} \right)^{n+1}\dfrac{\Sigma_C}{\Sigma_H}}.
\label{eq:eta_star}
\end{equation}
The efficiency $\eta^{*}$ as a function of the Carnot efficiency $\eta_C = 1 - T_C/T_H$ is plotted in Fig.~\ref{fig:eta_star}. In the limiting cases $\Sigma_C/\Sigma_H \to 0$ and $\Sigma_C/\Sigma_H \to \infty$, Eq.~(\ref{eq:eta_star}) reduces to $\eta^{*} = \eta_C/(2-\eta_C)$ and $\eta^{*} = \eta_C/2$, respectively, defining the lower and upper bounds as reported in Refs.~\cite{Chen_Yan_1989, Esposito_2010,Yan_2012}. 

For $n>0$ and $\Sigma_C/\Sigma_H>0$, the curve $\eta^{*}$ in Fig.~\ref{fig:eta_star} asymptotically approaches the efficiency bounds; its slope tends to $1/2$ in the small-$\eta_C$ regime, matching the lower bound, and to $2$ as $\eta_C \to 1$, matching the upper bound. This contrasts with the previous low-dissipation model \cite{Esposito_2010}, where the slope of the $\eta^{*}$ curve does not match that of the bounds, and in particular diverges as $\eta_C \to 1$. The asymptotic approach enables exploration of the limiting behavior of $\eta^{*}$ at physically attainable values of $\eta_C$ well away from 0 and 1. For example, for $\Sigma_C/\Sigma_H=10$ and $n=3/2$, our curve of $\eta^{*}$ lies within 1\% of the upper bound when $\eta_C\geq 0.93$, and within 1\% of the lower bound when $\eta_C \leq 0.15$. This range can be tuned by varying $\Sigma_C/\Sigma_H$. 

\subsection{Small piston-speed limit}

The dissipation terms in Eq. (\ref{eq:P}) scale as $\bar v^2$, while the leading (reversible) contribution to the power scales linearly with $\bar v$. Consequently, for sufficiently small $\bar{v}$, the dissipative contribution becomes much smaller than the reversible one and may be neglected when $\bar v \ll 2\bar v_m$, where $\bar{v}_m$ is given by Eq. (\ref{eq:v_m}), corresponding to the slow-piston regime. In this regime, the power is approximated by
\begin{equation}
    P = \frac{\bar{v}A}{2}\frac{(T_H-T_C)\Delta S_H}{\left(\dfrac{T_H}{T_C}\right)^n V_b-V_a }.
\label{eq:P_small_speed}
\end{equation}
We calculate $\Delta S_H=\int_{V_a}^{V_b}dS$ by using Eq. (\ref{eq:entropy}) at $T=T_H$: 
\begin{equation}
\Delta S_H \propto 
\begin{cases}
\ln\left(V_b/V_a \right), &\textrm{classical}, \\
T_H\left(V_b^{2/3}-V_a^{2/3}\right), &\textrm{Fermi}, \\
T_H^{3/2}\left(V_b-V_a\right), &\textrm{Bose}, \\
T_H^3\left(V_b-V_a\right), &\textrm{photon}.
\end{cases}
\label{eq:Delta_S_H_gases}
\end{equation}
It can be seen that $T_H, T_C, V_a$, and $V_b$ characterize $P$ in Eq. (\ref{eq:P_small_speed}). By introducing the dimensionless parameters $\alpha = V_b / V_a > 1$ and $\beta = T_H / T_C > 1$, the power can be expressed as

\begin{equation}
    P \propto 
    \begin{cases}
      \dfrac{(1 - 1/\beta)\ln\alpha}{\beta^{3/2}\alpha - 1}, &\textrm{classical}, \\
    \dfrac{(\alpha^{2/3} - 1)(1 - 1/\beta)}{\beta^{3/2}\alpha - 1}, &\textrm{Fermi}, \\
    \dfrac{(\alpha - 1)(1 - 1/\beta)}{\beta^{3/2}\alpha - 1}, &\textrm{Bose}, \\
    \dfrac{(\alpha - 1)(1 - 1/\beta)}{\beta^{3}\alpha - 1}, &\textrm{photon}.
    \end{cases}
\label{eq:power}
\end{equation}
\begin{figure*}
\centering
\includegraphics[width=\linewidth]{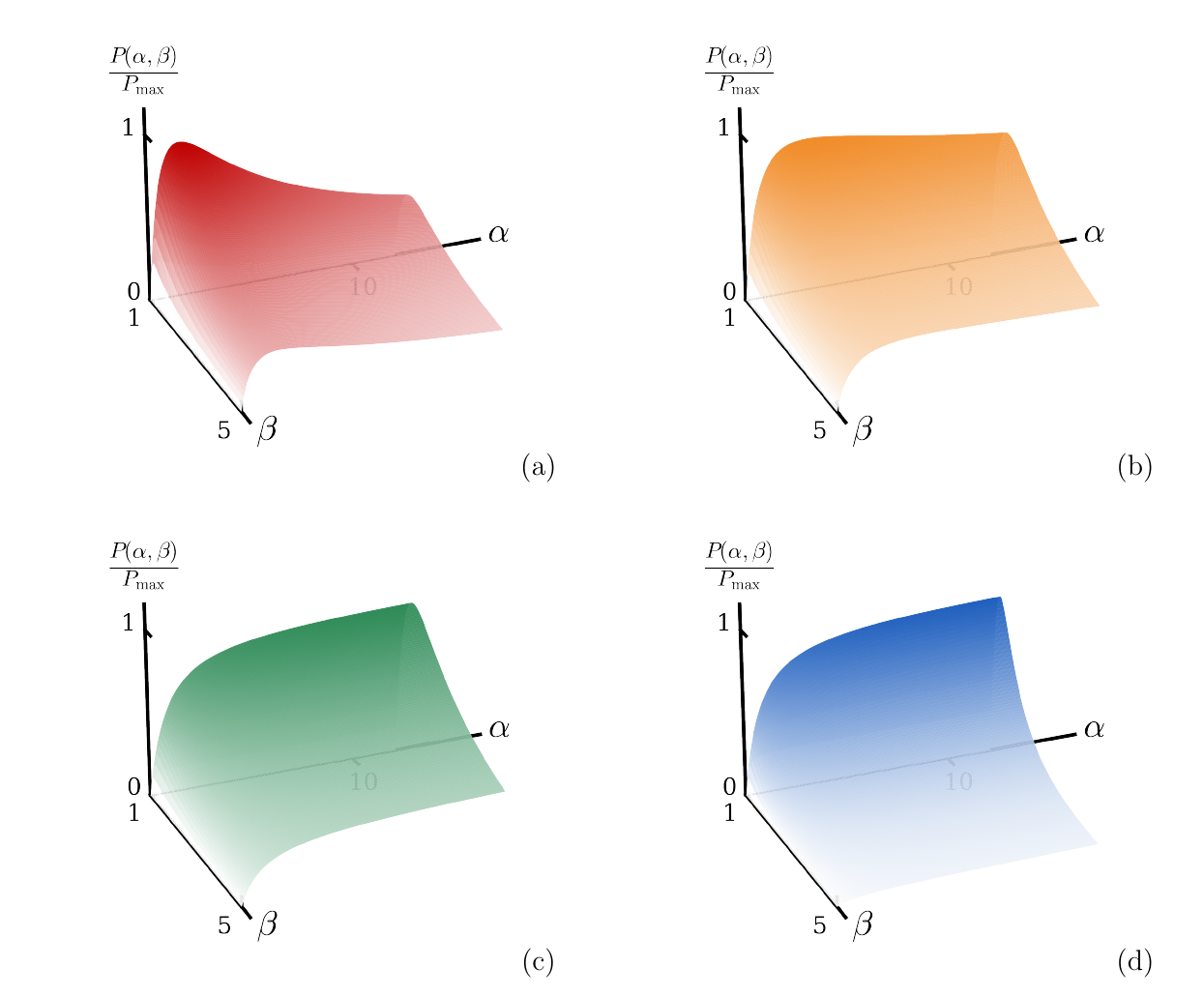}
    \caption{Power relative to its maximum as a function of the isothermal expansion volume ratio $\alpha>1$ and the source-sink temperature ratio $\beta>1$ for a) classical gas b) Fermi gas c) Bose gas and d) photon gas.}
\label{fig:P_alapha_beta}
\end{figure*}

The power $P(\alpha,\beta)$ relative to its maximum $P_{\textrm{max}}$ for different types of gases is graphically shown in Fig.~\ref{fig:P_alapha_beta}. For fixed $\alpha$, increasing $\beta$ initially raises the work per cycle but eventually lowers power due to longer adiabatic and cold isothermal strokes. At fixed $\beta$, classical and Fermi gases show well-defined power peaks, while Bose and photon gases exhibit broad plateaus. These features reflect how the entropy production scales with the cycle time, producing distinct power landscapes for different working substances. The power peaks at $\alpha = 2.091$ and $\beta = 1.492$ for the classical gas and at $\alpha = 3.571$ and $\beta = 1.573$ for the Fermi gas. For Bose and photon gases, the plateau regime at $\alpha \gg 1$ yields the maximum power at $\beta = 5/3$ and $\beta = 4/3$, respectively.

In the small-speed limit, the working substance remains close to the local equilibrium. In this near-quasistatic regime, the output power scales linearly with the piston speed, while the irreversible entropy production, and hence the deviation of the efficiency from the Carnot value, scales quadratically. Thus, as the speed tends to zero, the efficiency approaches the Carnot limit more rapidly than the power vanishes. Accordingly, in our analysis, the efficiency approaches the Carnot value in the quasistatic limit. Therefore, under the optimal conditions for $\alpha$, the efficiency at maximum power is $\eta^{*} = 1 - 1/\beta$, with $\beta$ taking the values specified above.

\section{Conclusion}

In conclusion, by varying the average piston speed, our model shows that the efficiency at maximum power in low-dissipation Carnot cycles is bounded by universal limits that can be asymptotically approached in physically realizable regimes. In the small piston-speed limit, the efficiency approaches the Carnot value, while the maximum power is determined by the source–sink temperature ratio and the isothermal expansion volume ratio, emphasizing the role of the working substance in shaping the power–efficiency trade-off.\\










\noindent\textbf{Data Availability Statement} All supporting data are included in the paper and are available from the corresponding author upon reasonable request.

\bibliography{sn-bibliography}

\end{document}